\pdfoutput=1
\documentclass[11pt]{article}
\usepackage[T1]{fontenc}
\usepackage[utf8]{inputenc}
\usepackage{lmodern,microtype}
\usepackage[margin=1in]{geometry}
\usepackage{amsmath,amssymb,amsthm,mathtools}
\usepackage{booktabs,array,tabularx}
\usepackage[shortlabels]{enumitem}
\usepackage{float}
\floatstyle{ruled}
\newfloat{algorithm}{tbp}{loa}
\floatname{algorithm}{Algorithm}
\newcounter{algstep}
\newcommand{\algio}[2]{\small\raggedright\textbf{Input}\enspace #1\par
  \textbf{Output}\enspace #2\par\smallskip}
\newenvironment{steps}{\begin{list}{\textcolor{black!56}{\scriptsize\arabic{algstep}}}{%
  \usecounter{algstep}\setlength{\leftmargin}{1.65em}\setlength{\labelsep}{.65em}%
  \setlength{\topsep}{0pt}\setlength{\itemsep}{1pt}\setlength{\parsep}{0pt}}}{\end{list}}
\newcommand{\algline}[2][0]{\item\begingroup\advance\leftskip by #1em\relax #2\par\endgroup}
\usepackage{tikz}
\usetikzlibrary{arrows.meta}
\usepackage[dvipsnames]{xcolor}
\usepackage[colorlinks=true,linkcolor=MidnightBlue,citecolor=MidnightBlue,urlcolor=MidnightBlue]{hyperref}
\usepackage{url}
\setlist{topsep=4pt,itemsep=2pt,parsep=0pt}
\newtheorem{theorem}{Theorem}[section]
\newtheorem{lemma}[theorem]{Lemma}

\theoremstyle{definition}

\theoremstyle{remark}
\newtheorem{remark}[theorem]{Remark}
\newcommand{\e}{\varepsilon}
\newcommand{\OPT}{\operatorname{OPT}}
\hypersetup{
  pdftitle={Optimal Bounds for Sliding-Window k-Center},
  pdfauthor={Jeff Giliberti, MohammadTaghi Hajiaghayi, and Morteza Monemizadeh}
}
\title{Optimal Bounds for Sliding-Window \texorpdfstring{\(k\)}{k}-Center}
\author{
Jeff Giliberti\thanks{\texttt{jeffgili@umd.edu}}\\
UMD\\
\and
MohammadTaghi Hajiaghayi\thanks{\texttt{hajiagha@umd.edu}}\\
UMD\\
\and
Morteza Monemizadeh\thanks{\texttt{m.monemizadeh@tue.nl}}\\
TU/e
}
\date{}

\begin{document}
\maketitle
\begin{abstract}
We present optimal bounds for \(k\)-center in the sliding-window model. We show a deterministic
\((4+\e)\)-approximation using \(O((k^2/\e)\log\alpha)\) space and a \((2+\e)\)-approximation using
\(O(k\sqrt{(N/\e)\log\alpha})\) space, where \(\alpha\) is the spread ratio and \(N\) is the window
size. We then prove that an approximation ratio of \(4\) requires \(\Omega(\sqrt{kN})\) space,
establishing that \(4+\e\) is tight for \(N\)-independent space and that the \(\sqrt{N}\) dependence
of our \((2+\e)\)-approximation is optimal.

Our results improve upon the work of Cohen-Addad, Schwiegelshohn, and Sohler [ICALP~'16], who
achieved approximation factor \(6+\e\) using \(O((k/\e)\log\alpha)\) space and showed an
\(\Omega(N^{1/3})\)-space lower bound for a better-than-\(4\) approximation in \(2\)-center.
\end{abstract}

\section{Introduction}
The \(k\)-center problem asks for \(k\) centers minimizing the maximum distance from any input
point to its nearest center, a fundamental objective in clustering, facility location, and data
summarization. When processing massive datasets, storing the entire input in memory is infeasible,
making \(k\)-center a canonical primitive for maintaining a compact summary of the
data. In the offline setting, Gonzalez's farthest-first traversal gives the classic
\(2\)-approximation~\cite{gonzalez}: at any target scale, greedily picking the farthest point from
the previously chosen centers either covers the input or finds \(k+1\) mutually separated points.
This structure is well suited to the classical (insertion-only) \emph{streaming model}, where
points arrive sequentially and, at the end of the stream, an algorithm must output a solution while
minimizing its space usage throughout. Because the optimal radius is unknown in advance,
 Guha~\cite{guha} adapts this greedy approach by maintaining a small set of radius
guesses and running a greedy extension of farthest-first traversal for each guess. This approach
yields a \((2+\e)\)-approximation using \(O((k/\e)\log(2/\e))\) space for any \(0<\e\le1\).

In many streaming applications, however, older observations lose relevance over time and summaries
must reflect only recent data, motivating the \emph{sliding-window model} introduced by Datar,
Gionis, Indyk, and Motwani~\cite{dgim}. This model generalizes insertion-only streaming by retaining
only the \(N\) most recent arrivals.
Building on foundational results on histogram frameworks~\cite{dgim,smoothhistograms}, this model
has recently attracted a lot of attention across clustering, sketching, numerical linear algebra,
differential privacy, online learning, and volume
estimation~\cite{bllm16,bdmuwz20,wz21,emmz22,hu25,bgwwz26,bbcw26}.

The expiration of points fundamentally changes the difficulty of \(k\)-center. A stored center can
expire while points it represented remain in the window, or an expiring center can cause the
optimal radius to drop sharply. A sliding-window algorithm must preserve both a current
solution and enough structure to recover when a much smaller radius becomes feasible. Cohen-Addad,
Schwiegelshohn, and Sohler~\cite{css} initiated the study of sliding-window \(k\)-center in general
metrics, obtaining a \((6+\e)\)-approximation in \(O(k(1+\log\alpha)/\e)\) retained points (where
\(\alpha\) denotes the spread ratio, i.e., the ratio between the largest and smallest
pairwise distances). For the special case of \(k=2\), they showed a \((4+\e)\)-approximation within the same
space bound and an \(\Omega(N^{1/3})\)-space lower bound for any algorithm with an approximation factor strictly below four. 

This left open three natural questions. First, can the general-metric upper bound for arbitrary \(k\) be improved
from \(6+\e\) to \(4+\e\), matching the two-center threshold? Second, is a \(4\)-approximation
attainable in \(N\)-independent space, or does the space lower bound already hold at factor \(4\)?
Finally, below factor \(4\), what is the tight space dependence on \(N\), and what approximation
factor can be achieved in sublinear \(o(N)\) space?

\paragraph{Our results.}
We nearly close the general-metric gap for sliding-window \(k\)-center, resolving both the
tight approximation ratio in \(N\)-independent space and the optimal dependence on the window length
\(N\) below factor four.

Our first result improves the \(N\)-independent upper bound from \(6+\e\) of~\cite{css} to \(4+\e\).

\begin{theorem}\label{t:main-four}
  For any \(\e\in(0,1]\) and spread ratio at most \(\alpha\), there is a
  deterministic sliding-window algorithm that maintains \(k\) centers with a
  \((4+\e)\)-approximation to the optimal radius using \(O((k^2/\e)\log(2\alpha))\) space.
\end{theorem}

We then prove that factor four already requires \(\Omega(\sqrt{kN})\) space for any \(k\ge 2\), strengthening the \(\Omega(N^{1/3})\) space lower bound for a factor strictly below four with \(k=2\)~\cite{css}. Our hardness result operates
in the same distance-oracle model of~\cite{css}, where distances can be queried only between
currently retained points, while arbitrary auxiliary information may be kept.

\begin{theorem}\label{t:main-hard}
For any \(N \ge k\ge 2\), any randomized sliding-window algorithm in the
distance-oracle model that returns \(k\) centers achieving a \(4\)-approximation with
probability at least \(2/3\) must retain \(\Omega(\sqrt{kN})\) points.
\end{theorem}

Finally, we obtain a \((2+\e)\)-approximation with a matching \(\sqrt{N}\)-space dependence.

\begin{theorem}\label{t:main-blocks}
For any \(\e\in(0,1]\) and spread ratio at most
\(\alpha\), there is a deterministic sliding-window algorithm that maintains \(k\)
centers with a \((2+\e)\)-approximation to the optimal radius using
\(O(k\sqrt{(N/\e)\log(2\alpha)})\) space.
\end{theorem}

The formal model, algorithms, and proofs appear in
Sections~\ref{s:model}--\ref{s:exacthard}. We assume a known upper bound
\(\alpha\) on the spread ratio, which can be dropped as discussed in Remark~\ref{r:unknown}.

Our main algorithmic ingredient is a new technique to handle expirations: a reverse greedy scan (from newest
to oldest) covers each point by a center arriving no earlier than it, ensuring that centers
do not expire before the points they cover. We discuss our approach in
Section~\ref{s:overview} and review further related work in Appendix~\ref{s:related}.

\section{Our Approach and Techniques}\label{s:overview}
This section outlines our main techniques. Section~\ref{s:overview-alg} presents our reverse
greedy scan technique, common to both algorithms, then shows how it yields a
\((4+\e)\)-approximation in \(O((k^2/\e)\log(2\alpha))\) space by maintaining \(O(k)\) greedy
scans (Section~\ref{s:overview-four}), and a \((2+\e)\)-approximation in \(O(k\sqrt{(N/\e)\log(2\alpha)})\)
space by partitioning the stream into blocks (Section~\ref{s:overview-blocks}). 
Section~\ref{s:overview-lower} then outlines our \(\Omega(\sqrt{kN})\) space lower bound.

\subsection{Greedy scans for sliding windows}\label{s:overview-alg}
At time \(t\), let \(W_t\) denote the current window, i.e., the set of \(N\) points inserted
last, and let \(\OPT(W_t)\) be its optimal \(k\)-center radius. Given an upper bound \(\alpha\)
on the spread ratio of the stream, geometrically-spaced radius guesses reduce the problem to
testing a fixed radius \(r\) in parallel across \(G=O(\log_2(2\alpha)/\e)\) guesses, at
the cost of an additive \(\e\) in the approximation factor. A
\emph{greedy scan} iterates through a sequence of points in a chosen order and picks a point as
a center whenever its distance to every previously chosen center exceeds \(2r\). If this scan ends up opening a
\((k+1)\)st center, then it stops and rejects \(r\): these centers are separated (i.e., their pairwise distances exceed \(2r\)), implying
\(\OPT(W_t)>r\), so a larger radius guess is needed. Otherwise, its at most \(k\) centers
\emph{cover} every scanned point within \(2r\).

\paragraph{Forward versus reverse greedy scans.}
A \emph{forward} greedy scan processes arrivals in chronological order (oldest to newest), so it
can be updated incrementally each time a new point at distance greater than \(2r\) from all
previous centers arrives. In insertion-only streams, centers never expire, so a single forward
greedy scan per guess maintains a \(2r\)-cover in \(O((k/\e)\log(2/\e))\) space~\cite{guha}.
Under sliding-window expirations, however, an old center can expire before the points it
covers. The prior \(O(kG)\)-space approach of~\cite{css} replaced each expiring
center by its most recent covered neighbor within \(2r\), leaving a subset of points that covers
\(W_t\) within \(4r\). The subsequent re-clustering of this subset into at most \(k\) centers
then incurs another \(2r\) hop, yielding a \((6+\e)\)-approximation.

Both of our algorithms handle expirations using a \emph{reverse} greedy scan, which applies the
same greedy rule in reverse chronological order (newest to oldest). Whenever a reverse greedy scan
skips an older point \(p\), it has already chosen a center \(z\) within \(2r\) of \(p\) that
arrived no earlier than \(p\). Moreover, because the chosen centers are ordered from newest to
oldest, they expire strictly from the back of the list, leaving at most \(k\) sets of subsequently
surviving centers. Our first algorithm applies reverse scans to stored centers from forward scans to prune older scans; our second divides the stream
into blocks and runs reverse scans on each block, eliminating the extra hop to
achieve factor \(2+\e\).

\subsubsection{A \texorpdfstring{\((4+\e)\)}{(4+eps)}-approximation in
  \texorpdfstring{\(N\)}{N}-independent space}\label{s:overview-four}
Consider the following forward greedy scan approach. At each arrival \(p_t\), we start a forward
greedy scan initialized with \(C_t=\{p_t\}\) and update all previous greedy scans started at earlier timesteps. 
Thus, each forward greedy scan \(C_s\) has \(p_s\) as its oldest center, and its at most \(k\)
centers cover all points in \([s,t]\) within \(2r\). Maintaining all \(N\) forward scans would
always provide a \((2+\e)\)-approximate solution, but requires \(\Omega(N)\) space, which is infeasible.

To achieve \(N\)-independent space, we maintain a sparse set of forward greedy scans, rather than a 
contiguous one, and periodically prune older scans so that only \(O(k)\) remain. 
The main challenge
in pruning scans is that of handling windows that start strictly between two consecutive retained scans
\(C_s\) and \(C_{s'}\) for \(s<s'\) and window start \(w \in (s,s')\). 
Specifically, neither \(C_s\) nor \(C_{s'}\) alone suffices: 
\(C_s\) covers every point in the window within \(2r\) but may include centers arriving before \(w\), 
whereas \(C_{s'}\) contains only centers inside the window but missed arrivals before \(s'\).

Our main ingredient to identify which scans to prune is a \emph{reverse greedy scan}. Whenever the number of kept forward
scans exceeds \(3k\), our reverse greedy scan identifies at most \(2k\) representative scans to retain. 
Let \(\mathcal C = \bigcup_s C_s\) be the union of all centers from the
\(3k+1\) forward scans currently stored. We run a reverse greedy scan on \(\mathcal C\), obtaining an
ordered list \(R\) of at most \(k\) centers. We associate each kept forward scan \(C_s\) with
the subset \(R_s\subseteq R\) of centers arriving at or after \(s\). Since centers expire strictly
from the end of \(R\), each \(R_s\) is a prefix of \(R\) whose size \(|R_s|\) is nonincreasing in
\(s\) and lies in \(\{1,\ldots,k\}\). Thus, we can partition the kept scans into at most \(k\)
maximal intervals, each sharing the same prefix \(R_s\). For each maximal interval, we then retain only
the earliest and latest scan. This procedure identifies at most \(2k\) forward scans to keep, 
reducing the space to \(O(k^2)\) per radius guess. To show that it works, two questions remain
to be addressed:
(1) why pruned forward scans are safe to discard, and 
(2) how to use the surviving scans to answer queries.

\begin{figure}[htb]
\centering
\begin{tikzpicture}[x=.83cm,y=.8cm,font=\small,>=Latex]
\fill[teal!8] (3.45,-.12) rectangle (10.25,1.48);
\draw[black!65,->] (0,0)--(10.45,0);
\foreach \x/\lab in {.35/s,1.9/p,3.45/w,4.7/x,6.9/s',8.5/z,10/t}{
  \draw[black!65] (\x,-.06)--(\x,.06);
  \node[below] at (\x,-.10) {\(\lab\)};}
\foreach \x in {1.9,4.7,8.5}{\fill (\x,0) circle (1.7pt);}
\draw[black!75,->] (4.65,.08) to[bend right=21]
  node[midway,above,inner sep=1pt,font=\footnotesize] {\(\le2r\)} (1.96,.08);
\draw[teal!65!black,->] (1.94,.14) to[bend left=30]
  node[midway,above,inner sep=1pt,font=\footnotesize] {\(\le2r\)} (8.46,.12);
\node[teal!60!black,anchor=east,font=\footnotesize] at (10.12,1.22) {current window};
\end{tikzpicture}
\caption{A window starts at \(w\), between two retained scans \(C_s\) and \(C_{s'}\) sharing
  the same reverse-scan prefix (\(R_s=R_{s'}\)). The center \(p\in C_s\) covering point \(x\)
  within \(2r\) can precede \(w\), while the reverse scan covers \(p\) within \(2r\) by a newer
  center \(z\in R_{s'}\) arriving at or after \(s'\), giving \(d(x,z)\le 4r\).}\label{fig:merge}
\end{figure}
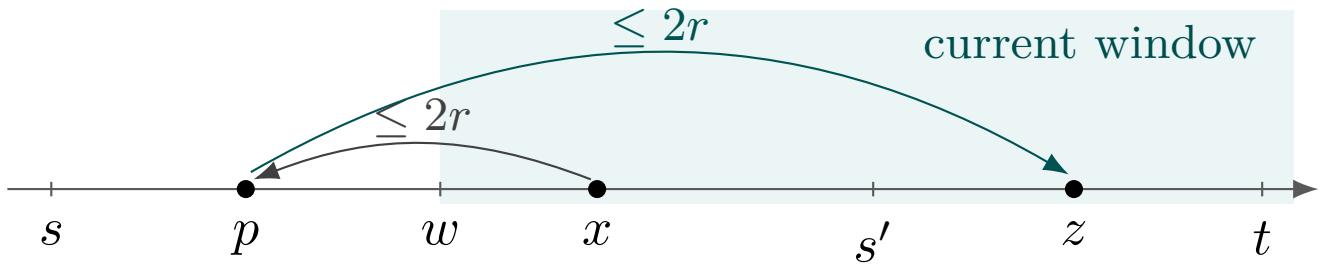

\paragraph{Pruning is safe.}
Consider a maximal interval of retained forward scans that share the same prefix of \(R\), with
earliest scan \(C_s\) and latest scan \(C_{s'}\).  
For any point \(x\) arriving in \([s,t]\), \(C_s\) contains a center \(p\) within
\(2r\) of \(x\), and the reverse scan either chose \(p\) or covered it within \(2r\) by a newer
center \(z\in R_s=R_{s'}\) that arrived at or after \(s'\) (see Figure~\ref{fig:merge}). Thus,
\begin{equation}\label{eq:four-hop}
  d(x,z)\le d(x,p)+d(p,z)\le 4r.
\end{equation}
Hence \(R_{s'}\) already covers every point in \([s,t]\) within \(4r\) using only centers arriving
at or after \(s'\), so all scans strictly between \(C_s\) and \(C_{s'}\) can safely be discarded.
Retaining the left endpoint \(C_s\) is necessary to achieve the desired approximation, as explained next.

\paragraph{Answering queries without compounding error.}
Consider a query for the current window \(W_t\) starting at time \(w=t-N+1\).
If the forward scan \(C_w\) has been kept, it directly gives a \(2r\)-cover of \(W_t\). 
In general, however, a window may start strictly between two consecutive retained scans.
Let \(C_{s'}\) be the earliest retained scan with \(s' > w\), and 
let \(C_s\) be the retained scan immediately preceding it, so \(s<w<s'\).
Here, note that scans with \(s<t-N+1\) are not discarded upon expiration, but 
stay stored until pruned by our reverse-scan procedure or discarded upon rejecting guess \(r\). 
Now, suppose that pruning occurred at time \(t_0\) and let \(R_{s'}\) be the reverse scan prefix 
associated with \(C_s\) and \(C_{s'}\). It is crucial to note that every point arriving in \((s,t_0]\) 
is already within \(4r\) of \(R_{s'}\) by~\eqref{eq:four-hop}.
The challenge lies in covering points that arrived after \(t_0\) using \(R_{s'}\) (or augmentation thereof).

We augment each reverse-scan prefix \(R_{s'}\) with a forward greedy scan that covers future arrivals.
Specifically, let \(Q_{s'}\) be the forward greedy scan initialized with \(R_{s'}\) at time
\(t_0\) and updated with every subsequent arrival after \(t_0\) whose distance to all current
centers exceeds \(2r\). Then, every arrival in \((t_0, t]\) is covered by \(Q_{s'}\) within distance
\(2r\). Moreover, every center in \(Q_{s'}\) arrived at or after \(s'\) and is thus unexpired.
Since \(Q_{s'}\) covers every arrival in \((s,t]\) within \(4r\)
using only centers arriving at or after \(s'\ge t-N+1\), it gives a \(4r\)-cover of \(W_t\).

Finally, it is worth noting that retaining the forward scans \(C_s\) and \(C_{s'}\) at the two
endpoints ensures that every later reverse scan still runs on the union of \(2r\)-covers of the
stream rather than on the \(4r\)-covers \(Q_{s'}\). Each pruning therefore incurs at most a
single extra \(2r\) hop from a \(2r\)-cover, preserving the \(4r\) bound across repeated
prunings. We present this algorithm and its analysis in more detail in Section~\ref{s:metricfour}.

\subsubsection{A \texorpdfstring{\((2+\e)\)}{(2+eps)}-approximation in square-root space}%
\label{s:overview-blocks}
Factor four above comes from two \(2r\) hops: from a point \(x\) to its forward-scan center
\(p\), and from that center to its newer reverse-scan center \(z\) (cf.~\eqref{eq:four-hop}). Our
approach to achieve factor \(2+\e\) removes the first hop by using a block-based approach, while
allowing a \(\sqrt{N}\) dependence in the space, which we later prove optimal in \(N\) among
distance-oracle algorithms.

We partition the stream into consecutive blocks of size \(B\). We store the \emph{current block}
explicitly in a buffer until it reaches size \(B\). We then run a reverse greedy scan directly on
it, identifying up to \(k\) centers covering all points in the block for each radius guess \(r\),
and discard the points of the block. Thus, each block within the current window is associated with
a set of centers, and the oldest block that contains the window start is associated with its
surviving centers, which cover the unexpired part of the block by the reverse greedy scan
property. The centers of these blocks provide a basis for the final solution: similar to the
previous algorithm, they cover their blocks but need to be augmented to cover future arrivals. In
particular, when a query arrives, the information associated with the oldest block (whose end
falls in the current window) will provide the desired clustering.

\begin{figure}[htb]
\centering
\begin{tikzpicture}[x=.91cm,y=.64cm,font=\small,>=Latex]
  \fill[black!7] (0,0) rectangle (2.55,.65);
  \fill[teal!9] (2.55,0) rectangle (5.2,.65);
  \fill[teal!9] (5.4,0) rectangle (8.4,.65);
  \fill[teal!9] (8.6,0) rectangle (11.6,.65);
  \draw (0,0) rectangle (5.2,.65);
  \draw (5.4,0) rectangle (8.4,.65);
  \draw (8.6,0) rectangle (11.6,.65);
  \draw[dashed,thick] (2.55,-.16)--(2.55,.95);
  \node[above] at (2.55,.95) {window start};
  \node[below] at (2.6,0) {oldest surviving block};
  \node[below] at (6.9,0) {completed block};
  \node[below] at (10.1,0) {current block};
  \draw[->,thick,teal!65!black] (5.05,1.65)--(2.8,1.65);
  \node[above,font=\footnotesize] at (3.92,1.65) {reverse greedy scan};
  \foreach \x in {3.05,3.95,4.8}{\fill[teal!70!black] (\x,.32) circle (2.1pt);}
  \node[anchor=east,font=\footnotesize,align=right] at (4.35,-1.55) {forward scans};
  \foreach \y/\lab in {-1.0/C_1,-1.55/C_2,-2.1/C_3}{
    \node[anchor=east,font=\footnotesize] at (5.08,\y) {\(\lab\)};
    \draw[->,black!70] (5.2,\y)--(11.5,\y);
    \fill[teal!70!black] (5.2,\y) circle (1.6pt);}
\end{tikzpicture}
\caption{Three reverse-scan centers survive past the window start in the oldest surviving block,
  giving unexpired prefixes \(C_1, C_2, C_3\). The forward greedy scan initialized with the
  oldest unexpired prefix \(C_3\) gives a \(2r\)-cover of the current window.}\label{fig:blocks}
\end{figure}
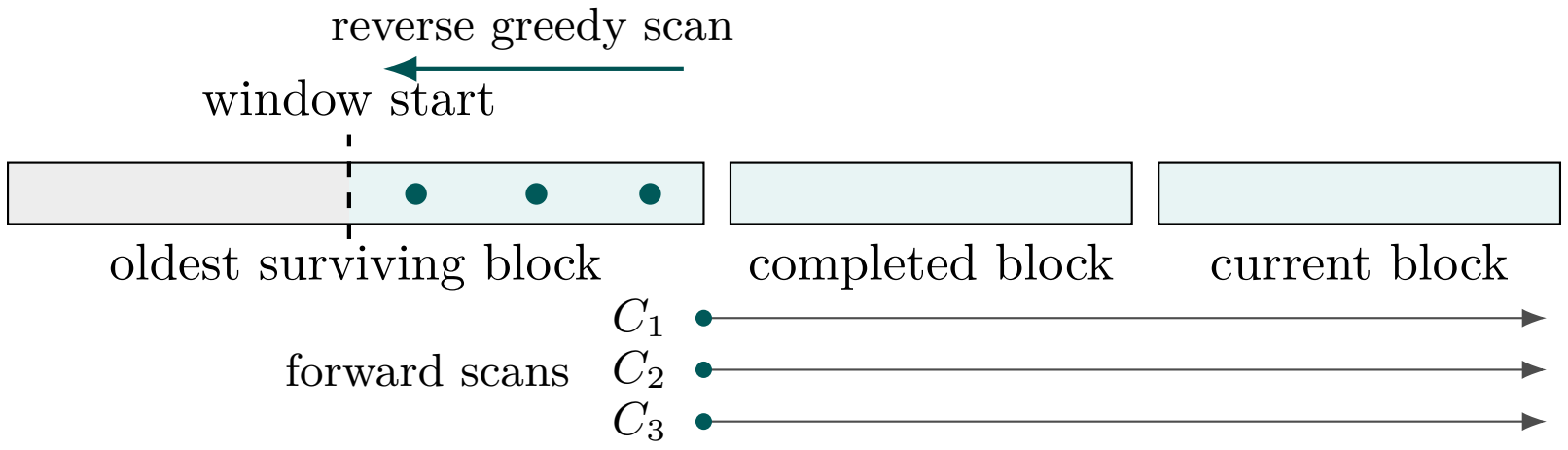

\paragraph{Augmenting blocks with forward scans.}
Let \(c_1,\ldots,c_\ell\) be the centers (ordered from newest to oldest) associated with the
oldest block whose end \(t'\) lies in the current window, i.e., \(t-N+1\le t'\), and let
\(C_i=\{c_1,\ldots,c_i\}\) denote its \(i\)-th prefix. If \(c_i\) is its oldest unexpired center,
then by the reverse greedy scan property, \(C_i\) covers the unexpired part of the block within
\(2r\). To cover future arrivals, we augment \emph{each} prefix \(C_i\), for \(i\in[\ell]\), with
a forward greedy scan. We initialize a forward greedy scan with \(C_i\) at time \(t'\), and
update it with every subsequent arrival after \(t'\). Here, it is crucial to run a forward greedy
scan for each \(C_i\) separately, as a joint scan starting from all of \(C_\ell\) could use an
older center in \(C_\ell\setminus C_i\) to cover later arrivals after \(t'\), leaving those
arrivals uncovered once that older center expires. Since there are at most \(k\) such prefixes
\(C_i\), we maintain at most \(k\) forward greedy scans per block and, to answer a query, we
retrieve the forward scan corresponding to the prefix ending at the oldest unexpired center of
that block (see also Figure~\ref{fig:blocks}).

\paragraph{Balancing block length.}
Each completed block stores at most \(k\) scans of size \(O(k)\) per guess, and at most \(1+N/B\)
completed blocks overlap \(W_t\), so all \(G\) guesses use \(O(B + k^2 G(1 + N/B))\) space. When
\(k^2G<N\), choosing \(B=\lceil k\sqrt{NG}\rceil\) balances \(B\) against \(k^2GN/B\) for
\(O(k\sqrt{NG})\) space; otherwise \(k^2G\ge N\), and storing the window explicitly uses
\(O(N)=O(k\sqrt{NG})\) space. We formalize this algorithm in Section~\ref{s:blocks}.

\subsection{Attaining factor four requires square-root space}\label{s:overview-lower}
Our lower bound applies to the natural class of distance-oracle algorithms, where distances can be
queried only between currently retained points, while arbitrary auxiliary state and past distances
may be kept. The \(\Omega(N^{1/3})\) space lower bound of Cohen-Addad, Schwiegelshohn, and
Sohler~\cite{css} in this model applies only to \(k=2\) for approximation factors strictly below
four. Establishing \(\Omega(\sqrt{kN})\) at \emph{exact} factor four poses two main challenges.
First, because an algorithm may remember past distances and adaptively decide which points to
retain, any construction hiding a target subset of points must prevent the algorithm from spotting
that subset while its points are still arriving. Second, to rule out an \emph{exact} factor-four
approximation, some point in the hidden subset must lie at distance strictly greater than
\(4\OPT(W_t)\) from every unexpired point outside it, without changing \(\OPT(W_t)\).

At a high level, our construction divides the stream into roughly square-root many consecutive
phases of equal size. We secretly select one random phase and alter only a few distances involving
a hidden pair of points inside it so that, when the query window later starts at that phase, every
point arriving after that phase lies strictly beyond \(4\OPT(W_t)\) from one of those hidden
points. Any factor-four algorithm must therefore output a point retained from the secret phase.
Because the secret phase is chosen uniformly at random, unless an algorithm detects it early, it
must retain at least one point from a constant fraction of the phases, requiring square-root
space. Scaling these hidden choices with \(k\) by interleaving far-apart copies then leads to
\(\Omega(\sqrt{kN})\) rather than \(\Omega(\sqrt{N})\) space.

\paragraph{The construction for two centers.}
To illustrate the core idea, we consider \(k=2\) and set
\(m=\lfloor\sqrt{N/2}\rfloor=\Theta(\sqrt{N})\). We start from a fixed \emph{unperturbed stream}
of \(m\) consecutive \emph{phases} \(0,\ldots,m-1\), where phase \(i\) consists of \(2m\) points
and has a decreasing radius scale \(r_i=2m-i\), which serves as the target optimal radius if the
query window starts at phase \(i\). We split each phase into two halves: a first half \(X\) of
\(m\) points at pairwise distance \(2r_i\), followed by a second half \(Y\) of \(m\) points each
at distance \(r_i\) from every other point in phase \(i\). Every point in phase \(i\) lies at
distance \(2r_i+1\) from every point in all later phases.

To hide a target subset inside this stream, we pick a uniformly random phase
\(I\in\{1,\ldots,m-2\}\) together with two random points \(f\in X\) and \(h\in Y\) in phase \(I\),
and let \(r=r_I\). Starting from the unperturbed distances above, we perturb only distances
involving \(f\) and \(h\): (i) inside phase \(I\), we raise \(d(f,y)\) to \(2r\) for every
\(y\in Y\setminus\{h\}\) so that \(h\) becomes the only \(Y\)-point within distance \(r\) of
\(f\); and (ii) to every point in a later phase, we raise the distance from \(f\) to \(4r+1\) and
from \(h\) to \(3r+1\) (preserving the triangle inequality and bounded spread). After the \(m\)
phases, we pad the stream with copies of the last point and append one final point \(z\) so that
the query window starts right at phase \(I\); we place \(z\) within distance \(r\) of all points
after phase \(I\), while keeping \(z\) at distance \(4r+1\) from \(f\).

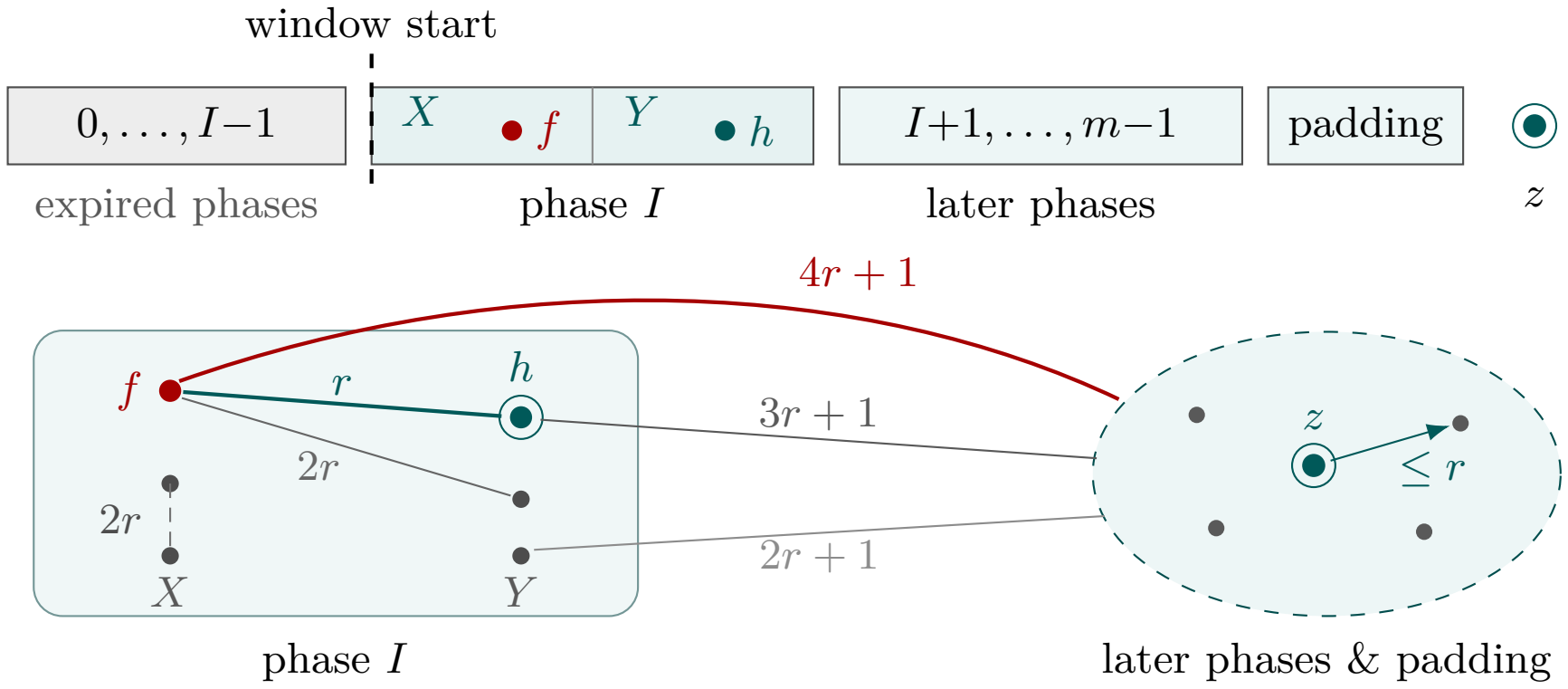
\begin{figure}[htb]
\centering
\begin{tikzpicture}[x=.95cm,y=.88cm,font=\small,>=Latex]
  \fill[black!7] (0,3.60) rectangle (2.6,4.24);
  \fill[teal!10] (2.8,3.60) rectangle (6.2,4.24);
  \fill[teal!7] (6.4,3.60) rectangle (9.5,4.24);
  \fill[teal!7] (9.7,3.60) rectangle (11.2,4.24);
  \draw[black!70] (0,3.60) rectangle (2.6,4.24);
  \draw[black!70] (2.8,3.60) rectangle (6.2,4.24);
  \draw[black!45] (4.5,3.60)--(4.5,4.24);
  \draw[black!70] (6.4,3.60) rectangle (9.5,4.24);
  \draw[black!70] (9.7,3.60) rectangle (11.2,4.24);
  \draw[dashed,thick] (2.8,3.44)--(2.8,4.52);
  \node[above,font=\footnotesize] at (2.8,4.50) {window start};
  \node[font=\footnotesize] at (1.3,3.92) {\(0,\ldots,I{-}1\)};
  \node[below,font=\footnotesize,black!65] at (1.3,3.56) {expired phases};
  \node[font=\footnotesize,teal!70!black] at (3.18,4.04) {\(X\)};
  \node[font=\footnotesize,teal!70!black] at (4.88,4.04) {\(Y\)};
  \fill[red!65!black] (3.88,3.88) circle (2.1pt);
  \node[right,font=\footnotesize,red!65!black] at (3.92,3.88) {\(f\)};
  \fill[teal!70!black] (5.52,3.88) circle (2.1pt);
  \node[right,font=\footnotesize,teal!70!black] at (5.56,3.88) {\(h\)};
  \node[below,font=\footnotesize] at (4.5,3.56) {phase \(I\)};
  \node[font=\footnotesize] at (7.95,3.92) {\(I{+}1,\ldots,m{-}1\)};
  \node[below,font=\footnotesize] at (7.95,3.56) {later phases};
  \node[font=\footnotesize] at (10.45,3.92) {padding};
  \fill[teal!70!black] (11.75,3.92) circle (2.4pt);
  \draw[teal!70!black] (11.75,3.92) circle (4.5pt);
  \node[below,font=\footnotesize] at (11.75,3.56) {\(z\)};

  \fill[teal!6,rounded corners=6pt] (0.2,-.15) rectangle (4.85,2.22);
  \draw[teal!50!black!55,rounded corners=6pt] (0.2,-.15) rectangle (4.85,2.22);
  \node[below,font=\footnotesize] at (2.52,-.22) {phase \(I\)};

  \fill[red!65!black] (1.25,1.72) circle (2.3pt);
  \node[left,font=\footnotesize,red!65!black] at (1.18,1.72) {\(f\)};
  \fill[black!70] (1.25,.95) circle (1.8pt);
  \fill[black!70] (1.25,.35) circle (1.8pt);
  \draw[black!55,densely dashed] (1.25,.95)--(1.25,.35);
  \node[left,font=\footnotesize,black!70] at (1.18,.65) {\(2r\)};
  \node[font=\footnotesize,black!65] at (1.25,.05) {\(X\)};

  \fill[teal!70!black] (3.95,1.50) circle (2.3pt);
  \draw[teal!70!black] (3.95,1.50) circle (4.5pt);
  \node[above,font=\footnotesize,teal!70!black] at (3.95,1.65) {\(h\)};
  \fill[black!70] (3.95,.82) circle (1.8pt);
  \fill[black!70] (3.95,.35) circle (1.8pt);
  \node[font=\footnotesize,black!65] at (3.95,.05) {\(Y\)};

  \draw[teal!70!black,thick] (1.35,1.71)--(3.80,1.51)
    node[midway,above,font=\footnotesize,inner sep=1.5pt] {\(r\)};
  \draw[black!60] (1.34,1.66)--(3.87,.85)
    node[midway,below left,font=\footnotesize,inner sep=1pt] {\(2r\)};

  \fill[teal!7] (10.15,1.03) ellipse (1.80 and 1.18);
  \draw[teal!60!black,dashed] (10.15,1.03) ellipse (1.80 and 1.18);
  \fill[teal!70!black] (10.05,1.10) circle (2.4pt);
  \draw[teal!70!black] (10.05,1.10) circle (4.5pt);
  \node[above,font=\footnotesize,teal!70!black] at (10.05,1.25) {\(z\)};
  \fill[black!65] (9.15,1.52) circle (1.7pt);
  \fill[black!65] (11.18,1.45) circle (1.7pt);
  \fill[black!65] (9.30,.58) circle (1.7pt);
  \fill[black!65] (10.90,.55) circle (1.7pt);
  \draw[teal!70!black,->] (10.18,1.14)--(11.10,1.43)
    node[midway,below right,font=\footnotesize,inner sep=1.5pt] {\(\le r\)};
  \node[below,font=\footnotesize] at (10.15,-.22) {later phases \& padding};

  \draw[red!65!black,thick] (1.32,1.80) .. controls (3.9,2.78) and (6.6,2.65) .. (8.55,1.65);
  \node[above,font=\footnotesize,red!65!black] at (6.55,2.40) {\(4r+1\)};
  \draw[black!65] (4.10,1.48)--(8.38,1.16)
    node[midway,above,font=\footnotesize,inner sep=1.5pt] {\(3r+1\)};
  \draw[black!45] (4.05,.40)--(8.44,.68)
    node[midway,below,font=\footnotesize,inner sep=1.5pt] {\(2r+1\)};
\end{tikzpicture}
\caption{The two-center lower-bound construction. A stream with \(m\) phases, padding,
  and final point \(z\), queried when the window starts at phase \(I\). In the current window
  \(W_t\), the circled centers \(\{h,z\}\) cover \(W_t\) within radius \(r\) (so
  \(\OPT(W_t)\le r\)), whereas the \(m>2\) points of \(X\) at pairwise distance \(2r\) force
  \(\OPT(W_t)\ge r\). Since every unexpired point outside phase \(I\) lies at distance \(4r+1\)
  from \(f\), any factor-four solution must return a point from phase \(I\).}\label{fig:lower}
\end{figure}

At this query, the two centers \(\{h,z\}\) cover \(W_t\) within radius \(r\) (\(h\) covers every
point in phase \(I\), and \(z\) covers all later phases and padding), so \(\OPT(W_t)\le r\). On
the other hand, \(X\) in phase \(I\) contains \(m>2\) points at pairwise distance \(2r\); any
two balls must place two of them in the same ball, forcing radius at least \(r\) and hence
\(\OPT(W_t)=r\). Yet every unexpired point outside phase \(I\) (including \(z\)) lies at distance
\(4r+1\) from \(f\), forcing an exact factor-four algorithm to return a retained point from
phase \(I\) (see also Figure~\ref{fig:lower}). Because phase \(I\) is chosen uniformly from \(\Theta(m)\)
disjoint phases, unless an algorithm detects phase \(I\) early, it must hold points from
\(\Omega(m)\) phases at the end of the \(m\)-phase stream, requiring \(\Omega(m)=\Omega(\sqrt{N})\)
space.

\paragraph{Defeating adaptivity via an unperturbed execution.}
Because an adaptive algorithm can change which points it retains as soon as it sees a perturbed
distance, we analyze it by coupling the real execution to a single fixed \emph{unperturbed
execution} on the unperturbed stream. The two executions stay identical until the algorithm queries a perturbed pair. Since querying a pair requires
holding both endpoints at once, the algorithm can detect a perturbation during the \(m\) phases
only if it retains \(f\) past the \(X\)-half of phase \(I\) (to compare \(f\) with \(Y\) or a
later phase) or retains \(h\) past phase \(I\) (to compare \(h\) with a later phase). If neither
happens, its memory at the end of the \(m\) phases matches the unperturbed execution; since
padding and \(z\) never re-introduce points of phase \(I\), succeeding then requires still
holding at least one point from phase \(I\) at the end of the \(m\) phases.

On this fixed unperturbed execution (which is independent of \(I,f,h\)), if the algorithm keeps
at most \(S\) points in expectation at any step, each of these three events has probability
\(O(S/m)\), since \(f\) and \(h\) are each uniform over \(m\) points and \(I\) is uniform over
\(\Theta(m)\) disjoint phases. Achieving constant success probability therefore requires
\(S=\Omega(m)=\Omega(\sqrt{N})\).

\paragraph{Scaling to general \(k\).}
For general \(k\ge 2\), we interleave \(K=\lfloor k/2\rfloor\) far-apart copies of this
construction, each with \(m=\Theta(\sqrt{N/k})\) phases (so \(Km=\Theta(\sqrt{kN})\)),
presenting all \(K\) copies' \(X\)-halves before their \(Y\)-halves in each phase and appending
one final point \(z\) per copy. We perturb only one randomly chosen copy in one random phase
\(I\): choosing each copy's final point \(z\) together with one \(Y\)-point from phase \(I\)
(\(h\) in the perturbed copy) uses \(2K\le k\) centers of radius \(r\), while the \(Km>k\)
separated \(X\)-points of phase \(I\) fix \(\OPT(W_t)=r\). On the unperturbed execution, \(f\)
and \(h\) are now each uniform over \(Km\) points across all \(K\) copies, and the perturbed
copy-phase pair is uniform over \(\Omega(Km)\) disjoint sets, so the same union bound yields
\(S=\Omega(Km)=\Omega(\sqrt{kN})\). We give the full construction in
Section~\ref{s:exacthard}.

\section{Model and common fixed-radius framework}\label{s:model}

We formalize the problem, model, and greedy scans, and present the fixed-radius framework shared by
Sections~\ref{s:metricfour} and~\ref{s:blocks}. Throughout, \(1\le k\le N\), \(0<\e\le1\), and
\(\alpha\ge1\) bounds the spread ratio of the stream.

\paragraph{Sliding window and objective.}
For a stream of points in a metric space \((\mathcal M,d)\), let \(p_t\) be the point arriving at
timestamp \(t\ge1\). At time \(t\), the current window \(W_t\) consists of the unexpired arrivals
from timestamp \(\max\{1,t-N+1\}\) through \(t\). For \(Z\subseteq W_t\), we write
\(f(W_t,Z)=\max_{x\in W_t}\min_{z\in Z}d(x,z)\); the optimal \(k\)-center radius is
\(\OPT(W_t)=\min_{Z\subseteq W_t,\,1\le |Z|\le k}f(W_t,Z)\). A \(\gamma\)-approximation returns at
most \(k\) unexpired centers \(Z\subseteq W_t\) with \(f(W_t,Z)\le\gamma\OPT(W_t)\).

\paragraph{Distance-oracle model.}
In the distance-oracle model of Guha and Cohen-Addad et al.~\cite{guha,css}, each point arrives
with an opaque \emph{handle}. Evaluating the distance between two points requires retained handles
for both. Once a point's handle is discarded, it becomes available again only if that point
reappears later in the stream. Any returned center must have a retained handle and an occurrence in
\(W_t\). Our upper bounds count both retained handles and auxiliary information. Our lower
bound counts only retained handles and allows arbitrary auxiliary information. 

\paragraph{Greedy scans.}
At radius \(r\), we call a set of points \emph{separated} if every pair of points in the set has
distance strictly greater than \(2r\). A \emph{greedy scan} at radius \(r\) begins with a separated
set of at most \(k\) initial centers (possibly empty). Scanning a sequence of timestamped arrivals
in a specified order (forward, from oldest to newest, or reverse, from newest to oldest), it adds an
arrival as a center whenever its distance from every already chosen center exceeds \(2r\), retaining
each chosen center's original timestamp. If the scan adds a \((k+1)\)st center, it stops and rejects
\(r\), indicating that a larger radius guess is needed.

\subsection{Common fixed-radius framework}
Our algorithms implements the standard fixed-radius framework guessing a target radius \(r\) for an approximation parameter
\(\lambda\in\{4,2\}\). On a query, it either returns at most \(k\) unexpired centers covering
\(W_t\) within distance \(\lambda r\), or rejects \(r\) because \(W_t\) contains \(k+1\) separated
points. By scaling, we assume all positive pairwise distances lie in \([1,\alpha]\) (see
Remark~\ref{r:unknown} for dropping this assumption). Our radius grid consists of \(0\) together
with a geometric progression from \(1\) with ratio \(1+\e/\lambda\) through the first value at
least \(\alpha\), giving \(G = 2 + \lceil \log_{1+\e/\lambda}(\alpha) \rceil = O(\log_2(2\alpha)/\e)\)
guesses. We run one copy of the fixed-radius algorithm per radius in parallel and return the centers from the smallest
accepting radius: Section~\ref{s:metricfour} uses \(\lambda=4\) in \(O(k^2G)\) space, and
Section~\ref{s:blocks} uses \(\lambda=2\) in \(O(k\sqrt{NG})\) space.

\paragraph{Rejected radii.}
As long as a greedy scan at radius \(r\) does not reject, every scanned point lies within distance
\(2r\) of a chosen center. Conversely, suppose \(W_t\) contains \(k+1\) separated points, and let
\(Z\subseteq W_t\) be an optimal set of at most \(k\) centers. Two of the \(k+1\) separated points,
say \(x\) and \(y\), must share a nearest center \(z\in Z\). By the triangle inequality,
\(2r<d(x,y)\le d(x,z)+d(z,y)\le 2\OPT(W_t)\), so \(\OPT(W_t)>r\).

\paragraph{Why some radius accepts.}
If \(W_t\) has at most \(k\) distinct points, then \(\OPT(W_t)=0\) and radius \(0\) accepts with an
exact cover. Otherwise, \(1\le\OPT(W_t)\le\alpha\). Let \(r^*\) be the smallest grid radius with
\(r^*\ge\OPT(W_t)\). By the rejection guarantee, \(r^*\) accepts, and
\(r^*\le(1+\e/\lambda)\OPT(W_t)\) since either \(r^*=1=\OPT(W_t)\) or the preceding grid radius is
below \(\OPT(W_t)\). The smallest accepting radius \(r\le r^*\) therefore returns centers
\(Z\subseteq W_t\) with
\(f(W_t,Z)\le \lambda r\le \lambda r^*\le \lambda(1+\e/\lambda)\OPT(W_t)=(\lambda+\e)\OPT(W_t)\).

\begin{remark}[Unknown spread]\label{r:unknown}
We can grow the radius grid online~\cite{ppp} without knowing \(\alpha\) in advance by tracking the
smallest positive distance from each arrival to the \(k+1\) most recent distinct points. To
initialize a smaller radius guess, we replay the previous summary's stored points, which either
yield \(k+1\) separated points or cover all surviving older points. For a new radius guess above
twice the previous maximum distance from the first point, the most recent prior arrival already
covers the earlier prefix. In the block algorithm of Section~\ref{s:blocks}, we assign doubling
batches of new radius guesses their own block lengths until storing the window explicitly is
cheaper.
\end{remark}

\section{A \texorpdfstring{\((4+\e)\)}{(4+eps)}-approximation in
  \texorpdfstring{\(N\)}{N}-independent space}\label{s:metricfour}

Let us fix a radius guess \(r\). Starting a forward greedy scan at every timestamp would always give a scan beginning right at each window start \(w=t-N+1\), covering \(W_t\) within \(2r\) using only unexpired centers, at the cost of \(\Theta(N)\) scans. Instead, we keep a sparse sorted list of \(O(k)\) timestamps and show how to answer queries whose window start falls between two consecutive timestamps.

We track when the guess \(r\) is too small via a \emph{rejection
timestamp} \(D\), initialized to \(D=-\infty\). Whenever a greedy scan rejects \(r\), its \(k+1\)
separated centers arrive at or after some timestamp, so \(r\) cannot cover any window starting at or
before that timestamp. We record the largest such timestamp in \(D\) and reject \(r\) on any window with \(w\le D\).

For each timestamp \(s'\) in the sorted list, let \(s\) denote the immediately preceding timestamp
(setting \(s=D\) for the earliest timestamp in the list). At each timestamp \(s'\), we store two
greedy scans with distinct roles:
\begin{itemize}
\item \emph{Forward scan} \(C_{s'}\), a standard forward greedy scan over all arrivals from
  timestamp \(s'\) onward, maintaining a \(2r\)-cover of \([s',t]\).
\item \emph{Augmented scan} \(Q_{s'}\), a scan whose centers all arrive at or
  after \(s'\) and cover all arrivals in \((s,t]\) within distance \(4r\).
\end{itemize}
Storing \(Q_{s'}\) at \(s'\) lets us answer any query with \(w\in(s,s']\) and \(w>D\)
(Algorithm~\ref{alg:four}): every center in \(Q_{s'}\) arrives at or after \(s'\ge w\) and covers
\((s,t]\supseteq[w,t]\) within \(4r\). Keeping the \(2r\)-covers \(C_{s'}\)
separate from the \(4r\)-covers \(Q_{s'}\) ensures that when we later prune intermediate timestamps,
we always rebuild new augmented scans from exact \(2r\)-covers rather than compounding the \(4r\) error.

\begin{algorithm}[H]
\caption{A \(4r\)-cover in \(N\)-independent space}\label{alg:four}
\algio{A new arrival \(p_t\) and/or a query with window start \(w=t-N+1\).}
{On a query, at most \(k\) unexpired centers covering
  \(W_t\) within \(4r\), or rejection.}
\begin{steps}
\algline{\textbf{On a query}, reject \(r\) if \(w\le D\); otherwise return \(Q_{s'}\) at the
  earliest timestamp \(s'\ge w\).}
\algline{\textbf{On an arrival}, feed \(p_t\) to all existing scans \(C_s,Q_s\) and append
  timestamp \(t\) with \(C_t=Q_t=\{p_t\}\).}
\algline[1]{If any scan rejects \(r\), set \(D\) to the largest timestamp of a rejecting scan and
  delete all timestamps at or before \(D\), keeping the scans of every surviving timestamp.}
\algline[1]{If more than \(3k\) timestamps remain, prune the list as described below.}
\end{steps}
\end{algorithm}

\paragraph{Pruning the scans.}
Whenever more than \(3k\) timestamps remain, we reduce the list to at most \(2k\) timestamps using a
reverse greedy scan. Let \(\mathcal C=\bigcup_s C_s\) be the union of all centers across the
surviving forward scans. We run a reverse greedy scan on \(\mathcal C\) (from newest to oldest
timestamp), and let \(R\) be its first \(k\) chosen centers, or all
of them if fewer than \(k\) are chosen. If this reverse scan rejects \(r\) by choosing a \((k+1)\)st
center at timestamp \(u\), all \(k+1\) chosen centers arrive at or after \(u\), so we set \(D=u\)
and delete all timestamps at or before \(u\).

For each remaining timestamp \(s\), let \(R_s\subseteq R\) be the subset of centers in \(R\)
arriving at or after \(s\). Because the reverse scan orders \(R\) from newest to oldest, each
\(R_s\) is a prefix of \(R\) whose length \(|R_s|\) is nonincreasing in \(s\). We partition the
remaining timestamps into maximal intervals sharing the same prefix length \(|R_s|\) (and thus the
same prefix \(R_s\)). We leave any singleton interval unchanged; for a maximal interval with
earliest timestamp \(s\) and latest timestamp \(s'\) (\(s<s'\)), we discard all timestamps strictly
between \(s\) and \(s'\), keep \(C_s,C_{s'},Q_s\), and replace \(Q_{s'}\) by a forward greedy scan
initialized with \(R_{s'}\). Every surviving forward scan \(C_s\) continues scanning all future
arrivals from \(s\), while the newly initialized \(Q_{s'}\) extends \(R_{s'}\) forward on subsequent
arrivals.

\subsection{Analysis}

After each update at time \(t\), timestamp \(t\) is in the list, every listed timestamp exceeds
\(D\), and the following invariants hold:
\begin{enumerate}[(i)]
\item If \(D\) is finite, there exist \(k+1\) separated points arriving at or after \(D\).
\item For each listed timestamp \(s'\) with predecessor \(s\) (or \(s=D\) for the earliest),
  \(C_{s'}\) is the forward greedy \(2r\)-cover of \([s',t]\), and \(Q_{s'}\) covers \((s,t]\)
  within \(4r\) using centers arriving at or after \(s'\). Both \(C_{s'}\) and \(Q_{s'}\) are
  separated sets of size at most \(k\).
\end{enumerate}
Query correctness for \(w=t-N+1\) follows directly: if \(w\le D\), then \(W_t\) contains \(k+1\)
separated points by~(i), validating rejection; otherwise the earliest listed \(s'\ge w\) exists
(since \(t\) is kept) with predecessor \(s<w\le s'\), so by~(ii) \(Q_{s'}\) gives an unexpired
\(4r\)-cover of \((s,t]\supseteq[w,t]\).

\paragraph{Arrivals and rejection timestamps.}
At \(t=1\), timestamp \(1\) with \(C_1=Q_1=\{p_1\}\) satisfies both invariants. On a later arrival
\(p_t\), every existing scan that does not reject \(r\) covers \(p_t\) within \(2r\), and the new
timestamp \(t\) with \(C_t=Q_t=\{p_t\}\) covers \(\{t\}\). If a scan at timestamp \(s\) rejects \(r\), its \(k+1\) chosen centers are
separated and arrive at or after \(s\), so advancing \(D\) to the largest such \(s\) and deleting
all timestamps at or before \(D\) preserves~(i). The same holds if a reverse scan during pruning
rejects \(r\) at timestamp \(u\): its \(k+1\) chosen centers arrive at or after \(u\), and every
point in \(\mathcal C\) comes from some \(C_s\) with timestamp at least \(s>D\), so \(u>D\) strictly
advances \(D\).

After either deletion, let \(s'\) be the oldest surviving timestamp. Its previous predecessor was
at most the new \(D\) (even when a rejection timestamp \(u\) falls strictly between two
timestamps), so \(Q_{s'}\) already covers \((D,t]\) within \(4r\). Every later surviving timestamp
keeps its predecessor. Finally, the newest timestamp \(t\) always survives.

\paragraph{Pruning.}
The next lemma (proved in Appendix~\ref{a:prefix}) shows that merging any maximal interval sharing
the same reverse-scan prefix preserves invariant~(ii).

\begin{lemma}\label{l:prefix}
During pruning at time \(t\), suppose surviving timestamps \(s\le s'\) satisfy \(|R_s|=|R_{s'}|\).
Then \(R_{s'}\) covers all arrivals in \([s,t]\) within \(4r\), using only centers arriving at or
after \(s'\).
\end{lemma}

For each pruned maximal interval with endpoints \(s<s'\), Lemma~\ref{l:prefix} shows that
initializing \(Q_{s'}\) with \(R_{s'}\) establishes invariant~(ii) at pruning time, and extending
\(Q_{s'}\) forward covers later arrivals within \(2r\). Keeping both endpoints preserves \(Q_s\)
for the preceding interval, the predecessor of the next interval, and timestamp \(t\); keeping
every surviving \(C_s\) unchanged ensures later prunings again start from exact \(2r\)-covers.

\paragraph{Space.}
Since \(|R_s|\in\{1,\ldots,k\}\), keeping at most two timestamps per prefix size leaves at most
\(2k\) timestamps after pruning and at most \(3k+1\) during an update. With two scans of at most
\(k\) centers per timestamp, the algorithm uses \(O(k^2)\) space per radius guess. Across all
\(G\) guesses in the framework of Section~\ref{s:model}, this uses
\(O(k^2G)=O((k^2/\e)\log(2\alpha))\) space and proves Theorem~\ref{t:main-four}.

\section{A \texorpdfstring{\((2+\e)\)}{(2+eps)}-approximation in square-root space}\label{s:blocks}

We assume that \(k^2G<N\), since, if \(k^2G\ge N\), storing the entire window explicitly and running
Gonzalez's farthest-first traversal~\cite{gonzalez} already achieves a \(2\)-approximation in
\(O(N)=O(k\sqrt{NG})\) space.
 We partition the stream into consecutive blocks of size
\(B=\lceil k\sqrt{NG}\rceil\), keeping the \emph{current block} stored explicitly in a
single buffer shared across all radius guesses. Once the current block accumulates \(B\)
arrivals, we summarize it for each radius guess, release its stored points, and start a new empty
block; we refer to each summarized block as a \emph{completed block}.

At query time \(t\) with window start \(w=t-N+1\), every completed block after the oldest
completed block intersecting \([w,t]\) lies entirely inside \(W_t\), so only that oldest completed
block can be partially expired. To cover its unexpired part directly within \(2r\) without keeping
its points, we run a reverse greedy scan over the block at completion time,
recording up to \(k\) centers \(c_1,\ldots,c_\ell\) in scan order (and the timestamp of a
\((k+1)\)st center if the scan rejects \(r\)). Because \(c_1,\ldots,c_\ell\) are ordered from
newest to oldest, the centers surviving past any future window start \(w\) always form a nonempty
prefix \(C_i=\{c_1,\ldots,c_i\}\) covering the unexpired part of the block within \(2r\). However, not
knowing in advance which prefix will survive at query time, we launch a separate forward greedy scan
initialized with each prefix \(C_i\) (\(i=1,\ldots,\ell\)) and feed all subsequent arrivals to these
scans (Algorithm~\ref{alg:blocks}).

\begin{algorithm}[H]
\caption{A \(2r\)-cover in square-root space}\label{alg:blocks}
\algio{Block length \(B\) and a new arrival \(p_t\) and/or a
  query at radius guess \(r\) with window start \(w=t-N+1\). Initially all blocks are empty.}
{On a query, at most \(k\) unexpired centers covering \(W_t\) within \(2r\), or rejection.}
\begin{steps}
\algline{\textbf{On an arrival}, discard blocks whose last timestamp is less than
  \(t-N+1\). Feed \(p_t\) to each forward scan of the remaining blocks; if a scan rejects this radius, stop it and record its rejection.}
\algline[1]{Append \(p_t\) to the current block. When its length reaches \(B\), summarize it as described below, delete unused points, and start a new empty block.}
\algline{\textbf{On a query}, find the oldest completed block intersecting \([w,t]\). If none
  exists, run a forward greedy scan over the unexpired part of the current block, rejecting \(r\) if
  a \((k+1)\)st center is chosen and otherwise returning its centers.}
\algline[1]{Reject \(r\) if that block's reverse-scan rejection timestamp is at least \(w\).}
\algline[1]{Otherwise, let \(i\) be the number of centers among \(c_1,\ldots,c_\ell\) arriving at or
  after \(w\), and inspect the forward scan for \(C_i\): reject \(r\) if it has rejected, otherwise
  return its centers.}
\end{steps}
\end{algorithm}

\paragraph{Summarizing a block.}
For each radius guess \(r\), we run a reverse greedy scan over all \(B\) arrivals of the block from
newest to oldest and record up to \(k\) chosen centers \(c_1,\ldots,c_\ell\) (with their
timestamps) in scan order. If the reverse scan chooses a \((k+1)\)st center, it stops and we record
that center's timestamp as the block's reverse-scan rejection timestamp for \(r\). For each
\(i=1,\ldots,\ell\), we initialize a separate forward greedy scan with initial centers
\(C_i=\{c_1,\ldots,c_i\}\); these scans process all arrivals starting from the \emph{next} arrival
after the block. Whenever a forward scan later rejects \(r\), we discard its centers and keep only a
rejection flag. 

\subsection{Analysis}

\paragraph{Correctness.}
Consider a query at time \(t\) with \(w=t-N+1\) for a radius guess \(r\). If no completed block
intersects \([w,t]\), then \(W_t\) lies inside the current block and the forward scan over its
unexpired arrivals suffices. Otherwise, let \(b^*\) be the oldest completed block intersecting
\([w,t]\). Because its reverse greedy scan visited \(b^*\) from newest to oldest, it processed all
unexpired arrivals of \(b^*\) (timestamp at least \(w\)) first. If it rejected \(r\) at timestamp
\(u\ge w\), all \(k+1\) chosen centers arrived at or after \(w\), validating rejection. Otherwise,
the centers among \(c_1,\ldots,c_\ell\) arriving at or after \(w\) form a prefix
\(C_i=\{c_1,\ldots,c_i\}\) with \(i\ge 1\) (the newest arrival of \(b^*\) has timestamp at least
\(w\) and is chosen as \(c_1\)), covering \(b^*\cap W_t\) within \(2r\). The forward greedy scan
initialized with \(C_i\) starts from separated centers in \(b^*\cap W_t\) and processes all
arrivals after \(b^*\) through \(t\): if it rejects \(r\), its \(k+1\) centers are separated
points in \(W_t\); otherwise its at most \(k\) unexpired centers cover all of \(W_t\) within
\(2r\).

\paragraph{Space.}
Each completed block keeps at most \(k\) forward scans of size \(O(k)\) per guess, using
\(O(k^2G)\) space. At most \(1+N/B\) completed blocks intersect \(W_t\), and the shared current
block uses \(O(B)\) space, for total space \(O(B+k^2G(1+N/B))\). For \(k^2G<N\), setting
\(B=\lceil k\sqrt{NG}\rceil\) balances \(B\) against \(k^2GN/B\) (with \(k^2G<k\sqrt{NG}\)),
yielding \(O(k\sqrt{NG})=O(k\sqrt{(N/\e)\log(2\alpha)})\) space and proving
Theorem~\ref{t:main-blocks}.

\section{A square-root space lower bound at factor four}\label{s:exacthard}

We prove Theorem~\ref{t:main-hard} for any \(2\le k\le N\) in the distance-oracle model of
Section~\ref{s:model}, using hard instances with spread ratio at most \(20\) and a single online
query. Let \(K=\lfloor k/2\rfloor\). We assume \(N\ge 32K\) (otherwise \(\sqrt{kN}=O(k)\), and \(k\)
distinct points at pairwise distance \(1\) already force \(\Omega(k)\) retained handles since
\(\OPT(W_t)=0\)), and set \(m=\lfloor\sqrt{N/(2K)}\rfloor\ge 4\).

\paragraph{The input stream.}
We consider a stream of \(K\) disjoint \emph{copies}, interleaved across \(m\) 
\emph{phases} indexed \(0,\ldots,m-1\). For each copy and phase, there is a \emph{cell}, which contains
\(m\) fresh \(X\)-points followed by \(m\) fresh \(Y\)-points. Within each phase, 
\(X\)-points arrive before \(Y\)-points, giving \(M=2Km^2\) arrivals in a fixed, publicly
known order.

For phase \(i\), we set \(r_i=2m-i\) and \(s_i=2r_i+1\). Initially, the pairwise metric distances
follow three rules: inside cell \(i\), any two distinct \(X\)-points lie at distance \(2r_i\) and
every distinct pair incident to a \(Y\)-point lies at distance \(r_i\); between any point in phase
\(i\) and any point in a later phase \(j>i\) of the same copy, the distance is \(s_i\); and any two
points in different copies lie at distance \(20m\).

\paragraph{Perturbing a hidden cell.}
We call the \(M\) arrivals with the distances above the \emph{unperturbed stream}. To hide a target
cell, we choose a phase \(I\in\{1,\ldots,m-2\}\) and one of the \(K\) copies uniformly and
independently at random. Inside the resulting \emph{hidden cell}, we choose \(f\) uniformly among
its \(X\)-points and \(h\) uniformly among its \(Y\)-points, independently conditional on the cell.
Let \(r=r_I\). Starting from the unperturbed distances, we make two perturbations:
\begin{enumerate}[(i)]
\item Inside the hidden cell, we set \(d(f,y)=2r\) for every \(Y\)-point \(y\ne h\) (keeping
  \(d(f,h)=r\)).
\item For points in phase \(I\), we set \(\phi(f)=2r\), \(\phi(h)=r\), and \(\phi(x)=0\) for every
  other point \(x\). For every \(x\) in phase \(I\) and every \(y\) in a later phase \(j>I\) of the
  same copy, we set \(d(x,y)=s_I+\phi(x)\).
\end{enumerate}
All other pairwise distances among the \(M\) arrivals keep their unperturbed values.

\paragraph{Padding, final points, and query.}
We append one \emph{final point} \(z\) per copy. For a point \(x\) in phase \(i\) of \(z\)'s copy,
we set
\[
   d(z,x)=
   \begin{cases}
   s_i & i<I,\\
   s_I+\phi(x) & i=I,\\
   r & i>I.
   \end{cases}
\]
Each final point \(z\) also lies at distance \(20m\) from every point in all other copies.

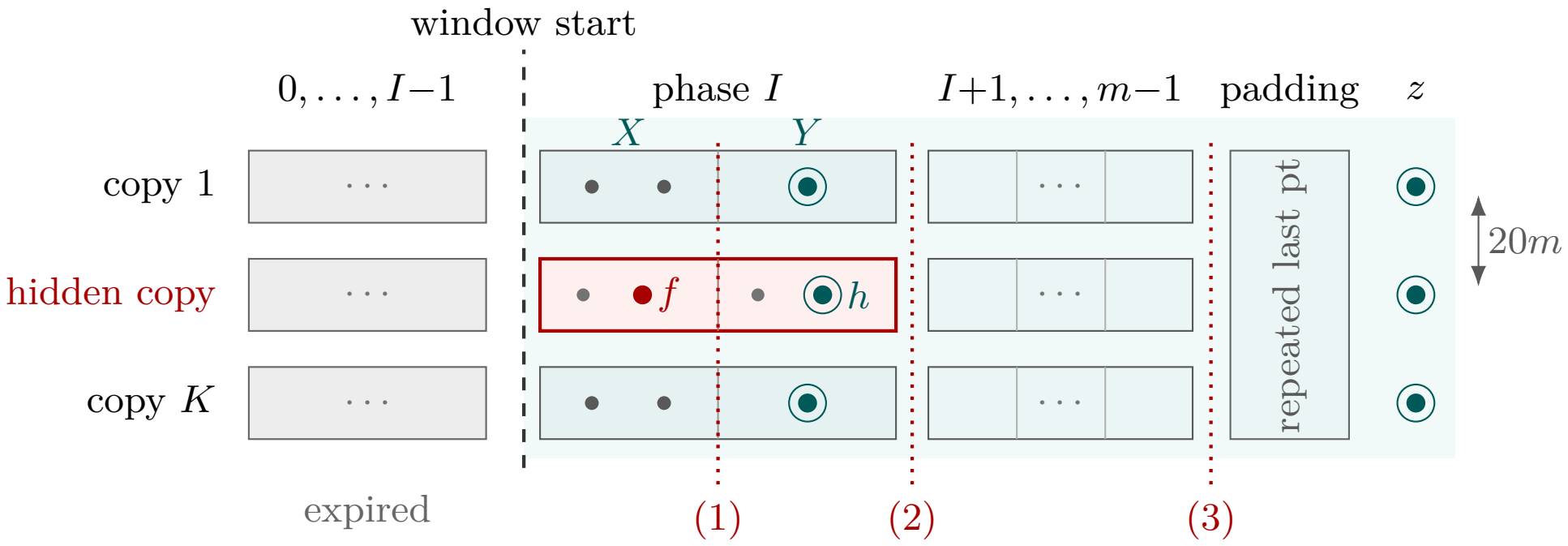
\begin{figure}[H]
\centering
\begin{tikzpicture}[x=.88cm,y=.84cm,font=\small,>=Latex]
  \fill[teal!5] (2.55,.32) rectangle (11.18,3.62);

  \node[font=\footnotesize] at (1.10,3.88) {\(0,\ldots,I{-}1\)};
  \node[font=\footnotesize] at (4.35,3.88) {phase \(I\)};
  \node[font=\footnotesize,teal!70!black] at (3.52,3.48) {\(X\)};
  \node[font=\footnotesize,teal!70!black] at (5.18,3.48) {\(Y\)};
  \node[font=\footnotesize] at (7.52,3.88) {\(I{+}1,\ldots,m{-}1\)};
  \node[font=\footnotesize] at (9.65,3.88) {padding};
  \node[font=\footnotesize] at (10.82,3.88) {\(z\)};

  \node[anchor=east,font=\footnotesize] at (-.15,2.95) {copy \(1\)};
  \node[anchor=east,font=\footnotesize,red!65!black] at (-.15,1.90) {hidden copy};
  \node[anchor=east,font=\footnotesize] at (-.15,.85) {copy \(K\)};

  \foreach \y in {2.60,1.55,.50}{
    \fill[black!7] (0,\y) rectangle (2.20,\y+.70);
    \draw[black!60] (0,\y) rectangle (2.20,\y+.70);
    \node[font=\footnotesize,black!55] at (1.10,\y+.35) {\(\cdots\)};
    \fill[teal!8] (6.30,\y) rectangle (8.75,\y+.70);
    \draw[black!65] (6.30,\y) rectangle (8.75,\y+.70);
    \draw[black!30] (7.12,\y)--(7.12,\y+.70);
    \draw[black!30] (7.94,\y)--(7.94,\y+.70);
    \node[font=\footnotesize,black!55] at (7.52,\y+.35) {\(\cdots\)};
    \fill[teal!70!black] (10.82,\y+.35) circle (2.2pt);
    \draw[teal!70!black] (10.82,\y+.35) circle (4.3pt);
  }

  \foreach \y in {2.60,.50}{
    \fill[teal!10] (2.70,\y) rectangle (6.00,\y+.70);
    \draw[black!65] (2.70,\y) rectangle (6.00,\y+.70);
    \draw[black!40] (4.35,\y)--(4.35,\y+.70);
    \fill[black!65] (3.18,\y+.35) circle (1.6pt);
    \fill[black!65] (3.85,\y+.35) circle (1.6pt);
    \fill[teal!70!black] (5.18,\y+.35) circle (2.2pt);
    \draw[teal!70!black] (5.18,\y+.35) circle (4.3pt);
  }

  \fill[red!6] (2.70,1.55) rectangle (6.00,2.25);
  \draw[red!65!black,thick] (2.70,1.55) rectangle (6.00,2.25);
  \draw[red!45!black!55] (4.35,1.55)--(4.35,2.25);
  \fill[black!55] (3.10,1.90) circle (1.5pt);
  \fill[red!65!black] (3.65,1.90) circle (2.2pt);
  \node[right,font=\footnotesize,red!65!black,inner sep=2pt] at (3.70,1.90) {\(f\)};
  \fill[black!55] (4.72,1.90) circle (1.5pt);
  \fill[teal!70!black] (5.32,1.90) circle (2.2pt);
  \draw[teal!70!black] (5.32,1.90) circle (4.3pt);
  \node[right,font=\footnotesize,teal!70!black,inner sep=3pt] at (5.42,1.90) {\(h\)};

  \fill[teal!8] (9.10,.50) rectangle (10.20,3.30);
  \draw[black!60] (9.10,.50) rectangle (10.20,3.30);
  \node[font=\footnotesize,black!65,rotate=90] at (9.65,1.90) {repeated last pt};

  \draw[dashed,thick,black!80] (2.55,.22)--(2.55,4.28);
  \node[above,font=\footnotesize] at (2.55,4.26) {window start};

  \draw[<->,black!65] (11.40,1.98)--(11.40,2.87)
    node[midway,right,font=\footnotesize,inner sep=2pt] {\(20m\)};

  \draw[dotted,thick,red!65!black] (4.35,.06)--(4.35,3.40);
  \draw[dotted,thick,red!65!black] (6.15,.06)--(6.15,3.40);
  \draw[dotted,thick,red!65!black] (8.92,.06)--(8.92,3.40);
  \node[below,font=\footnotesize,red!65!black] at (4.35,.06) {\((1)\)};
  \node[below,font=\footnotesize,red!65!black] at (6.15,.06) {\((2)\)};
  \node[below,font=\footnotesize,red!65!black] at (8.92,.06) {\((3)\)};
  \node[below,font=\footnotesize,black!60] at (1.10,.12) {expired};
\end{tikzpicture}
\caption{The \(K\times m\) copy--phase construction for general \(k\). Within each phase, \(X\)-points arrive before any \(Y\)-point, and distinct copies lie at metric distance
  \(20m\). The \(2K\le k\) circled points (one \(Y\)-point per copy in phase \(I\), choosing \(h\)
  in the highlighted hidden cell, plus the \(K\) final points \(z\)) cover \(W_t\) within radius
  \(r\), while the \(Km>k\) points in the \(X\)-half of phase \(I\) force \(\OPT(W_t)\ge r\). The
  dotted lines mark: (1)~\(X\)-half of phase \(I\),
  (2)~end of phase \(I\), and (3)~end of the \(m\) phases.}\label{fig:grid}
\end{figure}

After the \(M=2Km^2\) arrivals of the \(m\) phases, we append \(N-M+2IKm-K\) repeated arrivals of
the last point of phase \(m-1\) (strictly after phase \(I\)), followed by the \(K\) final points in
fixed order, and issue the query at time \(t=N+2IKm\). Because \(M\le N\), \(I\ge 1\), and
\(m\ge 4\), the number of padding arrivals is nonnegative, and since phases \(0,\ldots,I-1\)
contain \(2IKm\) arrivals, the query window \(W_t\) starts at the first point of phase \(I\)
(Figure~\ref{fig:grid}). We defer the analysis proving Theorem~\ref{t:main-hard} to
Appendix~\ref{a:exacthard}.

\bibliographystyle{alpha}
\bibliography{ref}

\section*{AI Usage}
In developing this work, the authors used OpenAI Astra to explore candidate constructions,
formalize proof sketches, and assist with writing and revision. We have rewritten the paper for human-centered exposition. We used additional AIs for review and copyediting. The authors take full responsibility for the manuscript's content and the correctness of results, including references.

\appendix

\section{Further related work}\label{s:related}
Guha's insertion-only algorithm achieves a \((2+\e)\)-approximation with
\(O((k/\e)\log(2/\e))\) space~\cite{guha}.
Pellizzoni, Pietracaprina, and Pucci obtain a \((2+\e)\)-approximation
using \(O(k\log(\alpha_W)\,(c/\e)^{D_W})\) space for an absolute constant \(c>1\),
where \(\alpha_W\) and \(D_W\) denote the spread ratio and doubling dimension of the current
window~\cite{ppp}. In Euclidean
space, Kim obtains a \((3+\e)\)-approximation for \(1\)-center with
\(O((1/\e)\log\alpha)\) stored points and a \((2+2\sqrt{3}+\e)\)-approximation for general
\(k\) with \(O((k/\e)\log\alpha)\) space~\cite{kim2020euclidean}.
Blank et al.\ obtain factor
\((6k+2)(1+\e)\) in \(O((k^2/\e)\log\alpha)\) space under arbitrary expiration times~\cite{expiry}.

For sliding-window \(k\)-center with \(z\) outliers, Bulboaca, Jamalabadi, and Schwiegelshohn
obtain factor \(6+\e\) in \(O((k+z)z\e^{-1}\log\alpha)\) space~\cite{bjs}, while
Pellizzoni, Pietracaprina, and Pucci obtain factor \(O(1)\) in general metrics and \(3+\e\) in
doubling dimension \(D\) using \(O(z(k+z)\log\alpha\log N)\) and
\(O((c/\e)^D z(k+z)\log\alpha\log N)\) space, respectively~\cite{ppp2022outliers}.

Several works study \(k\)-center in the dynamic setting, where points may be both inserted and
deleted and the focus is on the approximation factor achieved within a fast update time rather
than space consumption, typically using \(\Omega(N)\) space on a
window~\cite{cgs18, befhjmw23, fs25, bcflp25, bgghjm25, moretti2026lifetimes}.

\section{Proof of Lemma~\ref{l:prefix}}\label{a:prefix}
\begin{proof}
Consider any arrival \(x\) in \([s,t]\). By invariant~(ii), the forward scan \(C_s\) contains a
center \(p\) with timestamp at least \(s\) and \(d(x,p)\le 2r\). Because \(s>D\), any reverse-scan
rejection timestamp \(u\) is strictly smaller than \(s\), so the reverse scan on \(\mathcal C\)
reached \(p\) before stopping. Hence it either chose \(p\) or had already chosen a center \(z\)
with \(d(p,z)\le 2r\) and timestamp at least that of \(p\). Setting \(z=p\) in the first case, we
have \(z\in R_s\). Since \(R_s\) and \(R_{s'}\) are prefixes of the same ordered list \(R\) of equal
length, \(R_s=R_{s'}\), so \(z\) arrives at or after \(s'\) and
\(d(x,z)\le d(x,p)+d(p,z)\le 4r\).
\end{proof}

\section{Analysis of the square-root space lower bound}\label{a:exacthard}
We complete the proof of Theorem~\ref{t:main-hard} for the construction of Section~\ref{s:exacthard}.

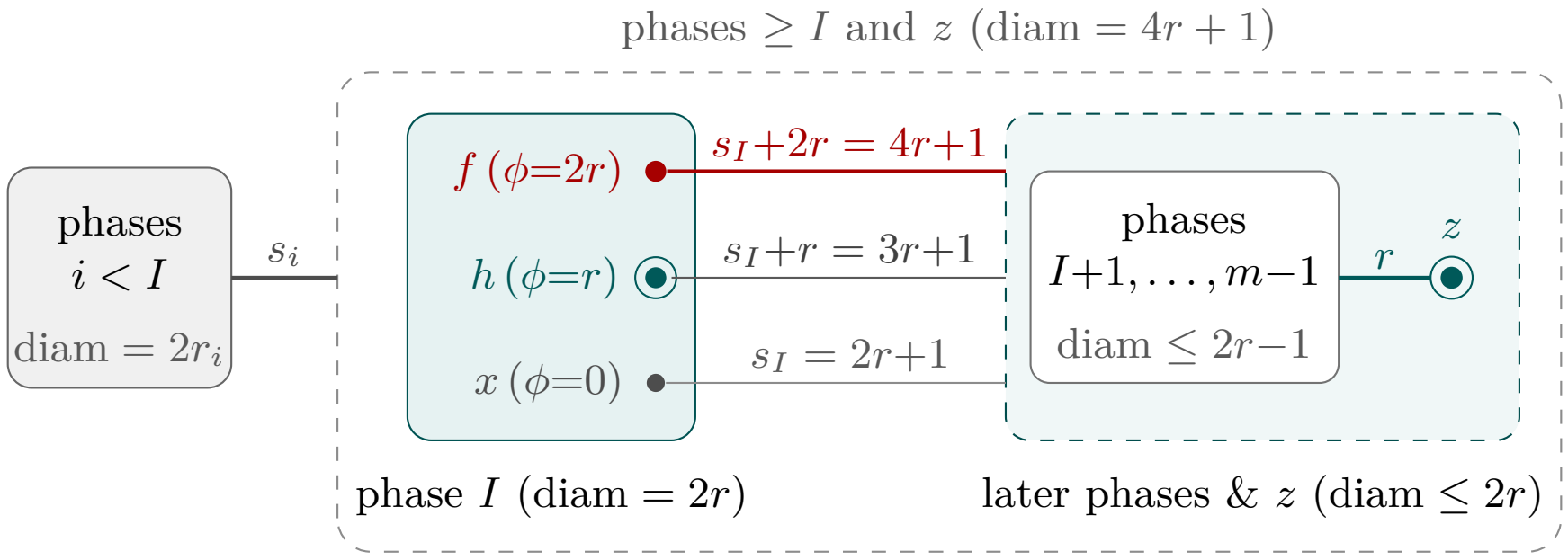
\begin{figure}[htb]
\centering
\begin{tikzpicture}[x=.83cm,y=.90cm,font=\small,>=Latex]
  \draw[black!45,dashed,rounded corners=7pt] (2.68,-.86) rectangle (13.52,3.06);
  \node[above,font=\footnotesize,black!65] at (8.10,3.08) {phases \(\ge I\) and \(z\) (\(\operatorname{diam}=4r+1\))};

  \fill[black!6,rounded corners=5pt] (-.24,.48) rectangle (1.74,2.28);
  \draw[black!60,rounded corners=5pt] (-.24,.48) rectangle (1.74,2.28);
  \node[align=center,font=\footnotesize] at (.75,1.62) {phases\\\(i<I\)};
  \node[font=\footnotesize,black!65] at (.75,.80) {\(\operatorname{diam}=2r_i\)};

  \draw[black!70,thick] (1.74,1.38)--(2.68,1.38)
    node[midway,above,font=\footnotesize,inner sep=2pt] {\(s_i\)};

  \fill[teal!10,rounded corners=5pt] (3.30,.05) rectangle (5.85,2.72);
  \draw[teal!65!black,rounded corners=5pt] (3.30,.05) rectangle (5.85,2.72);
  \node[below,font=\footnotesize] at (4.58,-.08) {phase \(I\) (\(\operatorname{diam}=2r\))};

  \fill[red!65!black] (5.50,2.25) circle (2.2pt);
  \node[left,font=\footnotesize,red!65!black] at (5.38,2.25) {\(f\,(\phi{=}2r)\)};
  \fill[teal!70!black] (5.50,1.38) circle (2.2pt);
  \draw[teal!70!black] (5.50,1.38) circle (4.3pt);
  \node[left,font=\footnotesize,teal!70!black] at (5.34,1.38) {\(h\,(\phi{=}r)\)};
  \fill[black!70] (5.50,.52) circle (1.9pt);
  \node[left,font=\footnotesize,black!70] at (5.38,.52) {\(x\,(\phi{=}0)\)};

  \fill[teal!6,rounded corners=5pt] (8.60,.05) rectangle (13.15,2.72);
  \draw[teal!60!black,dashed,rounded corners=5pt] (8.60,.05) rectangle (13.15,2.72);
  \node[below,font=\footnotesize] at (10.88,-.08) {later phases \& \(z\) (\(\operatorname{diam}\le 2r\))};

  \fill[white,rounded corners=4pt] (8.82,.52) rectangle (11.55,2.25);
  \draw[black!55,rounded corners=4pt] (8.82,.52) rectangle (11.55,2.25);
  \node[align=center,font=\footnotesize] at (10.18,1.62) {phases\\\(I{+}1,\ldots,m{-}1\)};
  \node[font=\footnotesize,black!65] at (10.18,.82) {\(\operatorname{diam}\le 2r{-}1\)};

  \fill[teal!70!black] (12.55,1.38) circle (2.3pt);
  \draw[teal!70!black] (12.55,1.38) circle (4.4pt);
  \node[above,font=\footnotesize,teal!70!black] at (12.55,1.55) {\(z\)};
  \draw[teal!70!black,thick] (11.55,1.38)--(12.37,1.38)
    node[midway,above,font=\footnotesize,inner sep=1.5pt] {\(r\)};

  \draw[red!65!black,thick] (5.60,2.25)--(8.60,2.25);
  \node[above,font=\footnotesize,red!65!black,inner sep=2pt] at (7.22,2.25) {\(s_I{+}2r=4r{+}1\)};
  \draw[black!65] (5.64,1.38)--(8.60,1.38);
  \node[above,font=\footnotesize,black!75,inner sep=2pt] at (7.22,1.38) {\(s_I{+}r=3r{+}1\)};
  \draw[black!45] (5.59,.52)--(8.60,.52);
  \node[above,font=\footnotesize,black!65,inner sep=2pt] at (7.22,.52) {\(s_I=2r{+}1\)};
\end{tikzpicture}
\caption{Layer-by-layer metric assembly of the hidden copy. Phases \(i>I\) are joined from last to
  first at \(s_i\) (diameter at most \(s_{I+1}=2r-1\)) and linked to \(z\) at distance \(r\),
  giving diameter at most \(2r\). Phase \(I\) is then attached via the \(1\)-Lipschitz shift
  \(s_I+\phi(\cdot)\), and earlier phases \(i<I\) are attached at constant distance \(s_i\)
  (since \(2s_i>\max\{4r+1,s_{i+1}\}\)).}\label{fig:metric}
\end{figure}

\paragraph{The distances form a metric.}
Each cell forms a metric because all of its positive distances lie in \([r_i,2r_i]\). Moreover, two
disjoint metric spaces can be joined at a constant distance \(L\) whenever both have diameter at
most \(2L\), as every triangle crossing the join has two sides of length \(L\). Within a single
copy, we assemble the cells of phases \(i>I\) from \(m-1\) down to \(I+1\), adjoining cell \(i\) at
distance \(s_i=2r_i+1\): its diameter is \(2r_i<2s_i\), and the later cells already assembled have
diameter at most \(s_{i+1}<s_i\). The resulting union of later phases has diameter at most
\(s_{I+1}=2r-1\), so adjoining the copy's final point \(z\) at distance \(r\) yields a metric of
diameter at most \(2r\) (Figure~\ref{fig:metric}).

Next we adjoin the copy's cell of phase \(I\) to the later phases and \(z\) via the distances
\(s_I+\phi(x)\). Observe that \(\phi\) is \(1\)-Lipschitz on this cell: in the hidden cell,
\(d(f,h)=r=|\phi(f)-\phi(h)|\), \(d(f,x)=2r=|\phi(f)-\phi(x)|\) for all \(x\notin\{f,h\}\), and
\(d(h,x)=r=|\phi(h)-\phi(x)|\) for all \(x\notin\{f,h\}\); in the other copies \(\phi\equiv 0\).
Hence for any two points \(x,x'\) in phase \(I\) and any point \(y\) in a later phase (or \(y=z\)),
we have \(|(s_I+\phi(x))-(s_I+\phi(x'))|\le d(x,x')\) and
\((s_I+\phi(x))+(s_I+\phi(x'))\ge 2s_I>2r\ge d(x,x')\). For one point \(x\) in phase \(I\) and two
later points \(y,y'\), the two crossing distances equal \(s_I+\phi(x)\ge s_I=2r+1\), while
\(d(y,y')\le 2r<2s_I\). Thus all triangles involving phase \(I\) hold.

Finally, we attach the earlier phases \(i<I\) from \(I-1\) down to \(0\) at constant distance
\(s_i\): cell \(i\) has diameter \(2r_i<2s_i\), and the already assembled part has diameter at most
\(\max\{4r+1,s_{i+1}\}<2s_i\) (since \(2s_{I-1}=4r+6>4r+1\)). Joining the \(K\) copies at distance
\(20m\) is valid because every within-copy distance is at most \(8m-3<20m\). All positive distances
are integers in \([m+1,20m]\), giving spread ratio at most \(20\).

\paragraph{A handle from the hidden cell.}
At the query, taking each copy's final point \(z\) together with one \(Y\)-point from phase \(I\)
(choosing \(h\) in the hidden cell) gives \(2K\le k\) unexpired centers covering \(W_t\) within
radius \(r\): each \(z\) covers its copy's later phases and padding, and each chosen \(Y\)-point
covers its cell of phase \(I\). Thus \(\OPT(W_t)\le r\). Conversely, phase \(I\) contains \(Km>k\)
unexpired \(X\)-points (since \(m\ge 4\) and \(K=\lfloor k/2\rfloor\)) at pairwise distances at
least \(2r\). Any \(k\) centers must place two of them in the same cluster, forcing radius at least
\(r\) and hence \(\OPT(W_t)=r\).

Within \(f\)'s copy, every unexpired point outside the hidden cell belongs to a later phase (or is
the final point \(z\)) and lies at distance \(s_I+\phi(f)=4r+1\) from \(f\); all points in other
copies lie at distance \(20m>4r+1\). Consequently, every \(4\)-approximate solution must return a handle from the hidden cell.

\paragraph{Coupling to the unperturbed execution.}
To handle adaptive algorithms that decide which handles to retain based on past oracle answers, we
couple the algorithm's execution on the perturbed stream to a single fixed \emph{unperturbed
execution} on the unperturbed stream, using the same random bits (drawn independently of \(I,f,h\),
and the hidden copy). Note that the unperturbed stream can be extended into a valid full input (for
example, with \(I=1\), unperturbed distances, and \(\phi\equiv 0\)).

Let \(S\) be the maximum, over all steps of the unperturbed stream, of the expected number of
handles retained by the algorithm at that step. Consider the following three events on the
unperturbed execution:
\begin{center}
\begin{tabular}{@{}lll@{}}
\toprule
Checkpoint & Handle still retained & Probability at most\\
\midrule
After the \(X\)-half of phase \(I\) & \(f\) & \(S/(Km)\)\\
After phase \(I\) & \(h\) & \(S/(Km)\)\\
After the \(m\) phases & Any point of the hidden cell & \(S/[K(m-2)]\)\\
\bottomrule
\end{tabular}
\end{center}
For each of the first two events, we condition on \(I\): the checkpoint is then fixed, and the
hidden point (\(f\) or \(h\)) is uniform over the \(Km\) points of its half across all \(K\) copies,
independently of the algorithm's state on the unperturbed execution. For the third event, the hidden
cell is uniform among \(K(m-2)\) disjoint cells, and any retained handle belongs to at most one cell.
Taking expectations over the algorithm's random bits yields all three bounds.

If neither of the first two events occurs, the real and unperturbed executions receive identical
distance-oracle answers throughout the \(m\) phases. Indeed, a perturbed within-cell pair involves
\(f\) and a \(Y\)-point of its cell, but every such \(Y\)-point arrives after the first checkpoint
(when \(f\) is no longer retained) and \(f\) never reappears. Similarly, a perturbed cross-phase
pair involves \(f\) or \(h\) and a point from a later phase, which arrives after the second
checkpoint (when neither \(f\) nor \(h\) is retained). Because the two executions agree up to the
first differing answer, neither kind of perturbed pair can be queried during the \(m\) phases, even
adaptively.

If the third event also fails to occur, the algorithm retains no handle from the hidden cell at the
end of the \(m\) phases. Because the subsequent padding and final points never re-introduce points
of the hidden cell, the algorithm cannot output a handle from the hidden cell at the query and
therefore fails. Thus success implies the union of the three events. Averaging the algorithm's
\(2/3\) success guarantee over the hidden choices and applying a union bound gives
\[
   \frac23\ \le\ \frac{2S}{Km}+\frac{S}{K(m-2)}\ \le\ \frac{4S}{Km}\qquad(m\ge 4).
\]
Hence some fixed step of the unperturbed stream
retains at least \(S\ge Km/6=\Omega(\sqrt{kN})\) handles in expectation (and therefore in the
worst case), using \(K=\lfloor k/2\rfloor\ge k/3\) and \(m\ge\tfrac12\sqrt{N/(2K)}\). This proves
Theorem~\ref{t:main-hard}.
\end{document}